\documentclass[letterpaper]{article} %
\usepackage[preprint]{aaai2027} %
\usepackage[hyphens]{url} %
\usepackage{graphicx} %
\usepackage{natbib} %
\usepackage{caption} %
\usepackage{booktabs}
\usepackage{array}
\usepackage{calc}
\usepackage{comment}
\usepackage{amsmath}
\usepackage{amssymb}
\usepackage{amsthm}
\usepackage{xcolor}
\usepackage{subcaption}
\graphicspath{{figures/}}
\DeclareGraphicsExtensions{.pdf,.png,.jpg,.jpeg}
\AtBeginDocument{%
  \setlength{\abovedisplayskip}{5pt plus 2pt minus 2pt}%
  \setlength{\belowdisplayskip}{5pt plus 2pt minus 2pt}%
  \setlength{\abovedisplayshortskip}{3pt plus 1pt minus 1pt}%
  \setlength{\belowdisplayshortskip}{3pt plus 1pt minus 1pt}%
  \setlength{\textfloatsep}{6pt plus 2pt minus 1pt}%
  \setlength{\dbltextfloatsep}{6pt plus 2pt minus 1pt}%
  \setlength{\intextsep}{6pt plus 2pt minus 1pt}%
}

\theoremstyle{definition}
\newtheorem{definition}{Definition}[section]
\newtheorem{proposition}[definition]{Proposition}
\newtheorem{remark}[definition]{Remark}

\providecommand{\href}[2]{#2}

\title{Rules, Not Roles: Evolving Mechanisms for Collective Search in Multi-Agent MLE 
}
\author{Jie Wu\textsuperscript{1,\textdagger}, Qian Li\textsuperscript{1,\textdagger}, Yixiong Zou\textsuperscript{2}, Cong Xiang\textsuperscript{1}, Yangru Huang\textsuperscript{1}, Xun Liu\textsuperscript{1},\\
Xin Xu\textsuperscript{1}, Haibin Lv\textsuperscript{1}, Jianyong Wang\textsuperscript{3}, Jun Zhang\textsuperscript{1,*}, Jie Jiang\textsuperscript{1}}
\affiliations{
\textsuperscript{1}Tencent \quad \textsuperscript{2}Huazhong University of Science and Technology\\
\textsuperscript{3}Tsinghua University\\
\textsuperscript{\textdagger}Jie Wu and Qian Li contributed equally to this work.\\
\texttt{formula\_wu@foxmail.com}, \texttt{kathieqli@tencent.com}\\
\textsuperscript{*}Corresponding author: \texttt{neoxzhang@tencent.com}
}

\begin{document}
\maketitle

\begin{abstract}

Multi-agent LLM systems are a promising interface for automated machine learning engineering (MLE), yet simply adding more agents does not yield stronger search: shared scalar rewards collapse proposal diversity prematurely, and credit that accrues only to the final submitter encourages information hoarding.
Existing frameworks mitigate these failures from the agent side---designing workflows, communication topologies, or orchestration policies that prescribe how agents should act. We pursue a complementary, system-side direction: rather than evolving individual agents, we evolve the rules of the environment in which they act.
We instantiate this principle in \textbf{AMMA} (Auto Mechanism-Driven
Multi-Agent MLE), a framework that treats mechanism rules as a search object that evolves across rounds. Drawing on primitives from mechanism design, information design, and dynamic mechanism design, AMMA defines coordination through five coupled rule facets---proposal, allocation, reward, information disclosure, and contribution attribution.
Each round's rules are committed before Workers act; real code execution and a private audit set then produce verifiable feedback that may update only the next round's rules, while the final test set remains untouched throughout search.
On KuaiRec and MLE-Bench-Lite, budget-aligned comparisons attribute consistent gains in ranking, diversity, sharing efficiency, and scaling to the mechanism layer, without which performance degrades as Workers increase.
Evolvable mechanism rules induce collective search, complementing agent-side evolution for multi-agent MLE.
\end{abstract}

\section{Introduction}
\label{sec:introduction}

\begin{figure}[t]
  \centering
  \includegraphics[width=0.92\columnwidth]{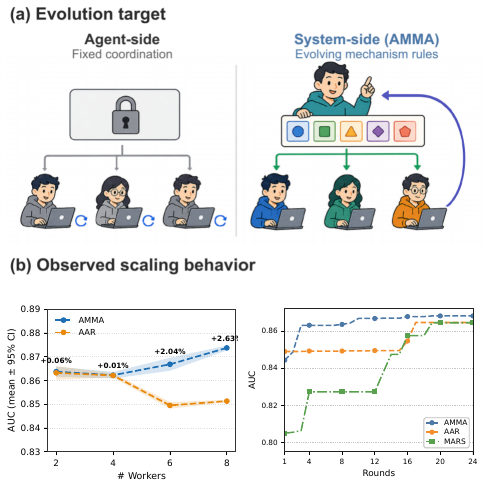}
  \caption{(a) Current self-evolving multi-agent systems mainly strengthen individual agents with simplified agent cooperation. To better organize the cooperation of agents, we propose a system-side evolving framework to evolve the rules in the environment that each agent acts in (instead of evolving individual agents). (b) This framework converts additional Workers into complementary search rather than redundant trials.}
  \label{fig:motivation}
\end{figure}

Large-language-model agents are becoming a practical interface for automated MLE~\cite{chan2024mlebench}.
Systems such as AIDE, MLE-STAR, ML-Master, and R\&D-Agent can inspect data, generate training code, repair failures, search model spaces, and iterate from experimental feedback~\cite{jiang2025aide,nam2025mlestar,liu2025mlmaster,zhu2026mlmaster,yang2025rdagent}.
Meanwhile, multi-agent systems allow multiple capable Workers to propose hypotheses, execute experiments, and share intermediate findings in parallel~\cite{li2023camel,wu2023autogen,hong2024metagpt}.

To enhance the multi-agent systems, a prevailing stream of work is to evolve agents across rounds~\cite{shinn2023reflexion,madaan2023selfrefine}. 
However, this would be difficult due to the conflicts between agents. For example,
when all Workers observe the same scalar reward and public history, they tend to converge prematurely on similar low-variance methods with fast feedback, causing proposal diversity to collapse.
When rewards belong only to the final submitter, Workers also lack incentives to disclose reusable intermediate findings, encouraging information hoarding and impeding collective learning.
To address this problem, 
prior work strengthens individual agents by designing role-based workflows, optimizing communication networks, or learning orchestration policies~\cite{shinn2023reflexion,hong2024metagpt,zhuge2024gptswarm,zhang2024aflow}.
However, these approaches primarily coordinate agents in the system from the \textbf{individual-agent side} (Figure~\ref{fig:motivation}a), instead of a \textbf{system side} that globally organizes how each agent should cooperate with each other.
This omission is especially consequential in long-horizon MLE, where limited execution budgets, selective disclosure, audit opportunities, and cross-round contributions jointly alter Worker incentives.
As in Figure~\ref{fig:motivation}(b), by adding more workers, the performance would drop if we only take multiple agents to evolve individually (AAR).

In this paper, we aim to develop a system-side evolving framework for the self-evolving multi-agent system (Figure~\ref{fig:motivation}a): rather than prescribing which action each Worker should take, we design the rules in the environment that they act in, and evolve the rules across rounds.
To overcome the complexity in agent cooperation, as economics has been developed to describe human cooperation in the real world,
we draw inspiration from economic mechanisms~\cite{bergemann2010pivot,pavan2014dynamic} to use common primitives from multi-participant interaction, mechanism design, information design, and dynamic mechanism design to formalize the structure of system rules.
This formalization will organize complex agent communications into concisely exchanged inputs and outputs, constraining what each agent should do or share with others.
Following this idea, we introduce AMMA (Auto Mechanism-Driven Multi-Agent MLE), which treats the rule itself as an object that can evolve across rounds.
AMMA freezes the task objectives and defines coordination through five coupled facets: proposal governance, resource allocation, reward composition, information disclosure, and contribution attribution.
The rule is committed before Workers act; real code execution and a private audit set then produce verifiable feedback that may update only the next round's rule, while the final test set remains untouched throughout search.
As shown in Figure~\ref{fig:motivation}(b), compared with traditional individual-agent side methods, we can effectively increase both the performance and capacity of multi-agent systems.

Our contributions are as follows:
\begin{itemize}
  \item To our knowledge, for the machine learning engineering task, we are the first to propose a system-side self-evolving multi-agent system, which formalizes rules in the environment that each agent acts in and evolves rules across rounds.
  \item Inspired by economics, we develop an operational five-facet dynamic mechanism that jointly controls proposal admission, resources, rewards, disclosure, and credit using private audits and shared-memory evidence.
  \item We evaluate AMMA on KuaiRec and MLE-Bench-Lite~\cite{gao2022kuairec,chan2024mlebench} and analyze the observed behavior through anytime efficiency, Worker scaling, mechanism trajectories, and facet ablations.
\end{itemize}

\section{Related Work}
\label{sec:related-work}

\subsection{LLM Agents and Multi-Agent Workflows}

LLM agents have evolved from single-turn QA to long-horizon task execution.
ReAct and Reflexion establish reasoning--action and verbal-reflection paradigms~\cite{yao2023react,shinn2023reflexion}.
In MLE, MLE-Bench, R\&D-Agent, MLE-STAR, ML-Master, AutoML-Agent, AutoKaggle, Agent K, and FM Agent demonstrate agents' ability to inspect data, build models, debug, and iteratively optimize~\cite{chan2024mlebench,yang2025rdagent,nam2025mlestar,zhu2026mlmaster,trirat2025automlagent,li2024autokaggle,grosnit2024agentk,li2025fmagent}.
Multi-agent frameworks such as CAMEL, AutoGen, AgentVerse, MetaGPT, and ChatDev extend single-agent capability through roles, task decomposition, and dialogue workflows~\cite{li2023camel,wu2023autogen,chen2024agentverse,hong2024metagpt,qian2024chatdev}.
These methods typically treat collaboration protocols as exogenous workflows, whereas AMMA treats the mechanism rules shaping Worker behavior as evolvable objects.

\subsection{Communication, Memory, and Credit}
Multi-agent collaboration depends on information flow, historical memory, and contribution attribution.
Multi-agent debate improves reasoning quality but can be limited by communication cost, error propagation, and premature convergence~\cite{du2023debate,khan2024multillmdebate}.
DyLAN, GPTSwarm, AFlow, MaAS, and sparse-communication debate study dynamic participant selection, graph structures, workflows, and communication topology~\cite{liu2023dylan,zhuge2024gptswarm,zhang2024aflow,zhang2025maas,liang2024sparse}.
Shared memory, selective access, privacy protection, and credit assignment have also been studied separately~\cite{foerster2018coma,schmidgall2025agentrxiv}.
These works address communication, memory, or credit separately, while AMMA incorporates information disclosure, shared memory, and citation-based credit into a unified mechanism state that affects future allocation, rewards, and mechanism updates.

\subsection{Economic Mechanisms for Multi-Agent LLMs}
Mechanism design, information design, and dynamic mechanism design provide foundational language for multi-participant interaction, incentives, and intertemporal feedback~\cite{hurwicz1973design,myerson1981optimal,maskin1999nash,kamenica2011bayesian,bergemann2010pivot,pavan2014dynamic}.
MAC-SPGG, Shapley-Coop, and Agora introduce reward redesign, Shapley-style credit, and auction-based task allocation into LLM multi-agent systems, respectively~\cite{liang2025macspgg,hua2025shapleycoop,zhou2026agora}.
These works demonstrate the value of mechanism-based coordination, but typically focus on a single mechanism dimension.
AMMA instead unifies proposal, allocation, reward, information, and credit into a dynamic mechanism state $M_t$ and updates it across rounds from real feedback in execution-driven MLE.
Thus, AMMA evolves the coordination mechanism, not merely the agents inside it.

\section{Method}
\label{sec:method}

We instantiate this system-side principle in AMMA, a mechanism-driven framework for multi-agent machine learning engineering (MLE) that evolves rules rather than roles: mechanism rules---governing proposal, allocation, reward, information disclosure, and contribution attribution---are dynamically optimizable objects that continuously shape Worker population search.
Under this rule environment, differentiated exploration, knowledge sharing, and long-term contribution emerge endogenously: one Mechanism Agent commits rules before Workers act, enforces them within rounds, and updates them across rounds from verifiable feedback, while Worker Agents submit proposals, execute experiments, and report feedback under the committed rules.
This section covers economic primitives (Section~\ref{sec:economic-group-interaction}), the five-facet mechanism instantiation (Section~\ref{sec:task-mechanism-instantiation}), the partially committed protocol (Section~\ref{sec:partial-commitment}), and shared memory with two-level self-evolution (Section~\ref{sec:communication-self-evolution}).

\begin{figure*}[t]
    \centering
    \begin{minipage}[t][0.285\textheight][t]{0.495\textwidth}
        \vspace{0pt}
        \centering
        \includegraphics[height=0.248\textheight,keepaspectratio,trim=59bp 3bp 76bp 8bp,clip]{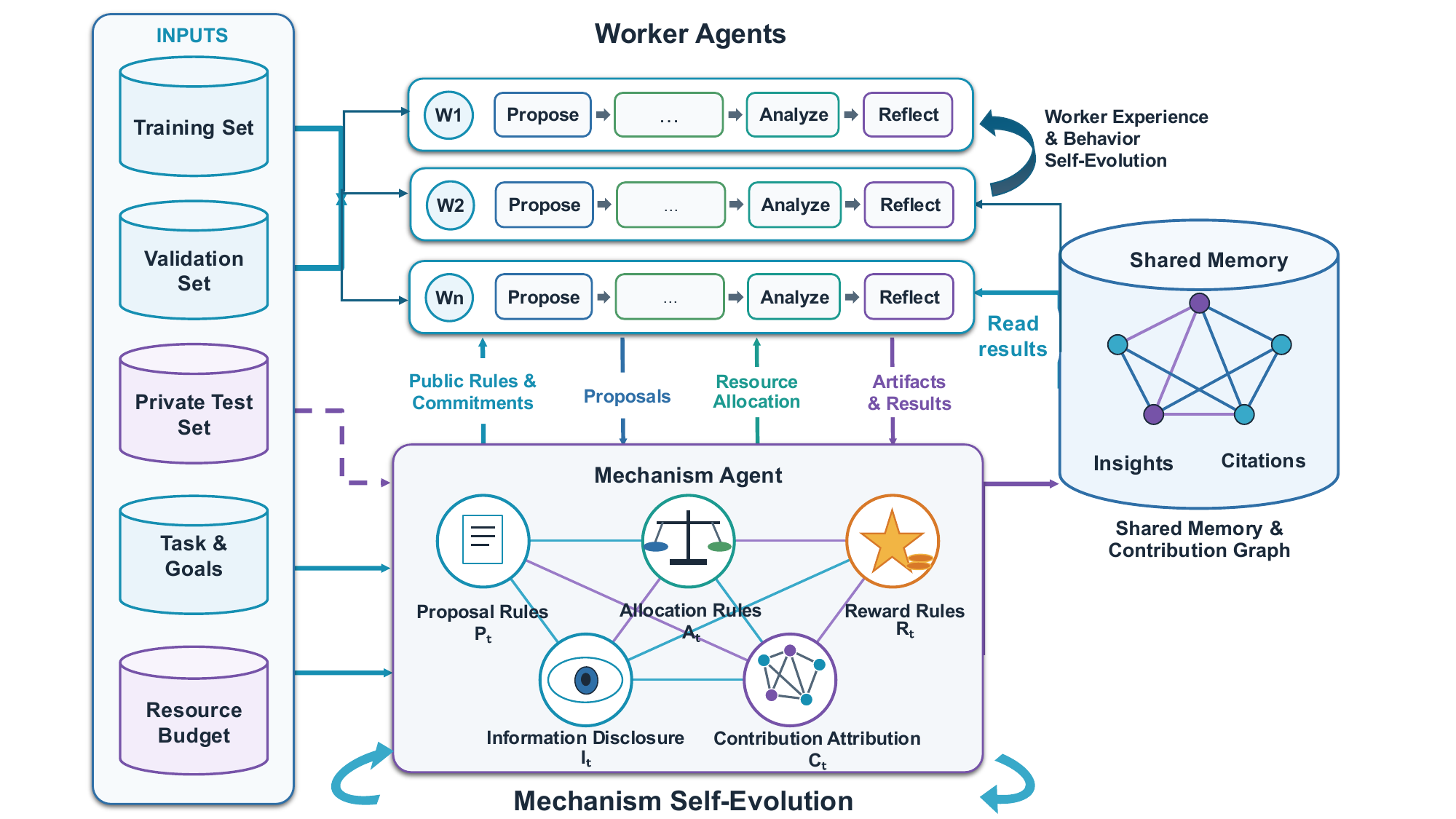}
        \vfill
        \par\small\textbf{(a)} Overall framework.
    \end{minipage}\hfill
    \begin{minipage}[t][0.285\textheight][t]{0.495\textwidth}
        \vspace{0pt}
        \centering
        \includegraphics[height=0.248\textheight,keepaspectratio,trim=0bp 16bp 11bp 8bp,clip]{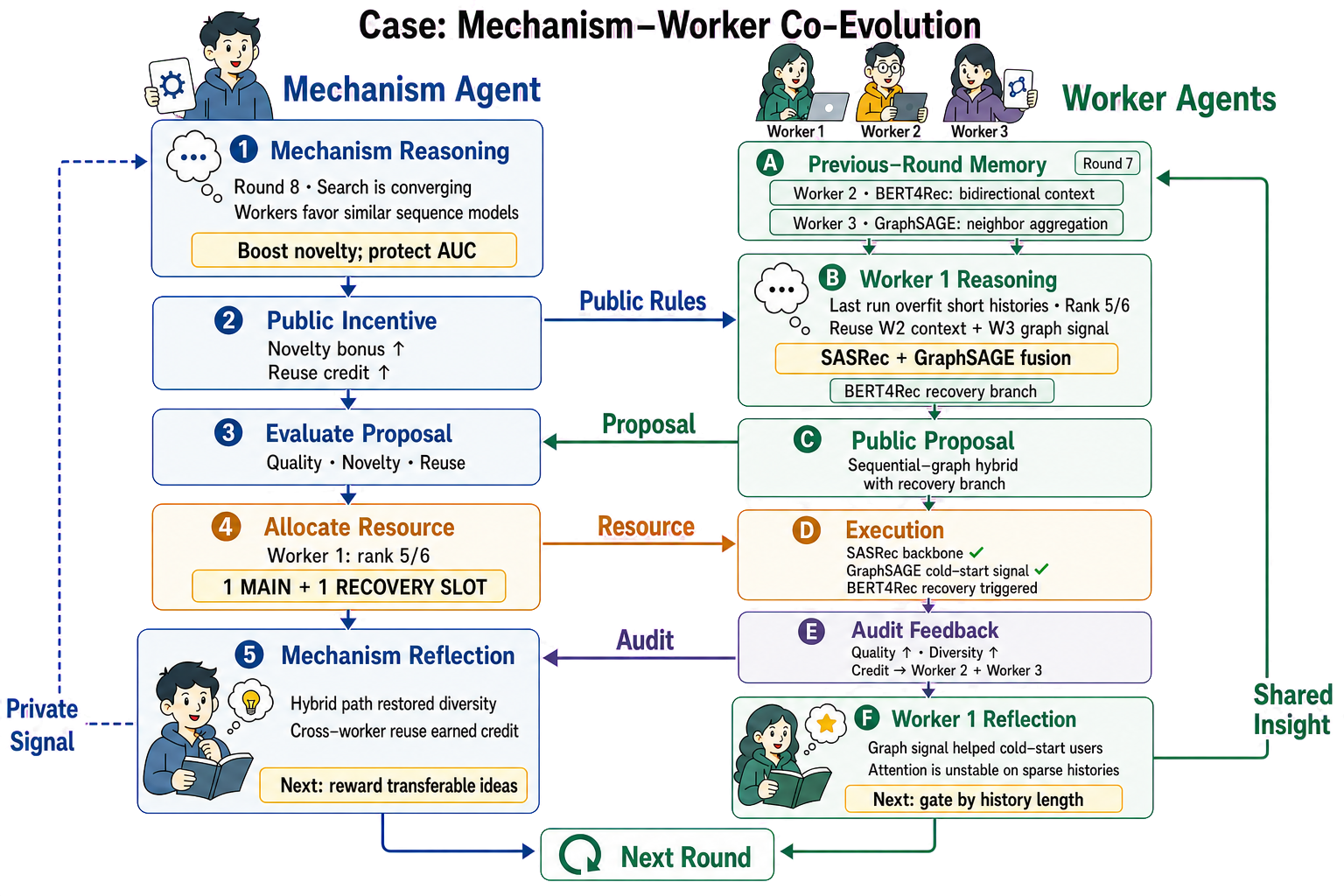}
        \vfill
        \par\small\textbf{(b)} One mechanism--Worker round.
    \end{minipage}
    \caption{Overview of AMMA: (a) the architecture with private-audit evaluation, shared memory, cross-round self-evolution, and a post-search final evaluation outside the search loop; (b) one round in which mechanism rules shape Worker proposal, execution, audit, and reflection.}
    \label{fig:amma-overview}
\end{figure*}

\subsection{Economic Primitives}
\label{sec:economic-group-interaction}
AMMA borrows four standard primitives from economics to organize its system structure, rather than introducing new theory: a standard non-cooperative game $G=(\mathcal{N},\{\mathcal{A}_i\}_{i\in\mathcal{N}},\{u_i\}_{i\in\mathcal{N}})$ specifies participants, action spaces, and utilities~\cite{vonneumann1944theory,nash1950equilibrium}, with private types $\Theta_i$ corresponding to Workers' private memories, capability profiles, and search states~\cite{harsanyi1967games}; mechanism design represents a mechanism as $\mathcal{M}=(\{\mathcal{M}_i\},g,\{t_i\})$, shifting focus from how participants act to how a designer sets message spaces, an outcome function, and payoff-feedback rules $t_i$, which in AMMA are not monetary transfers but correspond to rewards, credit, and future resource opportunities~\cite{hurwicz1973design,myerson1981optimal,maskin1999nash}; information design models disclosure as a signal structure $\pi(s\mid\theta)$ that shapes participants' actions~\cite{kamenica2011bayesian,bergemann2016bayes}; and dynamic mechanism design allows the mechanism to update across periods, ${M}_t=\Gamma(\mathcal{H}_{t-1},s_t)$~\cite{bergemann2010pivot,pavan2014dynamic}.
Table~\ref{tab:econ-to-amma-components} maps these primitives onto AMMA's three component groups: Worker state (who acts and from what state), mechanism rules (the rule variables the Mechanism Agent can commit to, enforce, and update), and evolution state (which records history and drives two-level self-evolution).

\begin{table}[t] \centering \scriptsize \setlength{\tabcolsep}{2.5pt} \renewcommand{\arraystretch}{1.12} \begin{tabular}{p{0.23\columnwidth}p{0.30\columnwidth}p{0.37\columnwidth}} \toprule \textbf{Component} & \textbf{Primitives} & \textbf{AMMA Instantiation / Role} \\ \midrule Worker state & $\mathcal{N}$, $\Theta_i$, $h_i^t$, $u_i$ & Workers, private memories, capability profiles, search preferences; defines who acts and from what state. \\ Mechanism rules & $\mathcal{M}_i$, $g$, $t_i$, $\pi(s\mid\theta)$ & $P_t,A_t,R_t,I_t,C_t$; rule variables committed, enforced, and updated by the Mechanism Agent. \\ Evolution state & $\mathcal{H}_t$, reputation, intertemporal incentives & $\mathcal{H}_t$, $\{\mu_i^t\}_i$, $q_t$, $G_t$, $M_{1:t}$, trust states; records history and drives Worker/Mechanism evolution. \\ \bottomrule \end{tabular} \caption{From economic primitives to AMMA components. Worker state captures participant-side variables, mechanism rules capture what the Mechanism Agent can commit to, enforce, and update, and evolution state carries mechanism history and feedback across rounds. Subscript $i$ indexes Workers, while $t$ indexes interaction rounds.} \label{tab:econ-to-amma-components} \end{table}

\subsection{Task and Mechanism Instantiation}
\label{sec:task-mechanism-instantiation}

We define an MLE task as $\mathcal{T}=(\mathcal{D}_{\mathrm{tr}},\mathcal{D}_{\mathrm{val}},\mathcal{D}_{\mathrm{audit}},\mathcal{D}_{\mathrm{test}},\mathcal{K},\mathcal{B})$, where the four data splits are the training set, visible validation set, mechanism-side private audit set, and untouched final test set, $\mathcal{K}$ specifies the task description, evaluation objectives, and data protocol, and $\mathcal{B}$ denotes the total resource budget.
Workers train, tune, and select using only $(\mathcal{D}_{\mathrm{tr}},\mathcal{D}_{\mathrm{val}})$; a mechanism-side evaluator scores each frozen artifact on $\mathcal{D}_{\mathrm{audit}}$ and returns only coarse feedback to the Worker, while $\mathcal{D}_{\mathrm{test}}$ remains outside proposal, audit, mechanism update, and candidate selection, and is evaluated exactly once on the selected artifact after search ends.

The round-$t$ mechanism state comprises five facets, $M_t=(P_t,A_t,R_t,I_t,C_t)$, instantiating the primitives of Section~\ref{sec:economic-group-interaction}: the proposal rule $P_t$ defines what Workers can submit (message space); the allocation rule $A_t$ selects which proposals enter real execution under a limited budget (allocation/outcome rule); the reward rule $R_t$ maps execution and audit outcomes into instantaneous payoffs (instantaneous payoff rule); the information disclosure rule $I_t$ determines what mechanism information, historical results, shared memories, and feedback signals are disclosed to Workers, and what audit details, private audit data, and internal trust states remain hidden (information structure); and the contribution attribution rule $C_t$ propagates cross-round payoffs to current and historical contributors through the citation graph (intertemporal credit/incentive rule).

$M_t$ is adjusted across rounds: when the population exhibits homogeneous search or a performance plateau, mechanism self-evolution adapts the incentive, resource, information, and credit rules to mitigate local optima and redundant trials. $M_t$ thus denotes a dynamic mechanism state rather than a static prompt or fixed collaboration template.

\subsection{Partially Committed Mechanism--Worker Protocol}
\label{sec:partial-commitment}

AMMA adopts a partially committed Stackelberg-style interaction protocol.
In Stackelberg games, a leader commits to a strategy or rule first, and followers respond after observing the commitment~\cite{stackelberg1934market,fudenberg1991game}.
AMMA instantiates this idea in multi-agent MLE: the Mechanism Agent first commits to a round-level mechanism and Workers then act under it; \emph{partial} commitment means the mechanism is frozen within a round, adaptable only across rounds, and decomposed into public and private parts.

Given the task objective, current budget, history, and mechanism memory, one round unfolds under the committed rules as follows: the Mechanism Agent generates and freezes the round mechanism; Workers submit structured proposals; the allocation rule selects the execution set; selected Workers execute and reflect in isolated sandboxes; the mechanism side audits under the pre-committed private configuration; and payoffs are settled by the reward and attribution rules:
\begin{equation}
\begin{aligned}
M_t
&= \mathrm{Commit}(\mathcal{K},\mathcal{B}_t,\mathcal{H}_{t-1},q_t), \\
p_i^t
&= \mathrm{Propose}_i(M_t^{\mathrm{pub}},h_i^t,\mathcal{H}_{t-1}), \\
(S_t,\{b_i^t\}_{i\in S_t})
&= \mathrm{Allocate}(\mathbf{p}^t,\mathcal{B}_t;M_t), \\
(x_i^t,\alpha_i^t)
&= \mathrm{ExecuteReflect}_i(p_i^t,b_i^t), \\
e_i^t
&= \mathrm{EvaluateAudit}(x_i^t,\alpha_i^t;M_t^{\mathrm{priv}}), \\
r_i^t
&= R_t(e_i^t;M_t), \\
\tilde r_i^t
&= C_t(r_i^t,G_t).
\end{aligned}
\label{eq:protocol}
\end{equation}

Here $M_t=(M_t^{\mathrm{pub}},M_t^{\mathrm{priv}})$: the public part provides Workers with stable behavioral expectations, while the private part hides audit data, audit thresholds, replay seeds, and internal trust states. Both parts are frozen and logged before proposals are received; private information is hidden from Workers but never permits ex-post rule rewriting.
The round's commitment, proposals, allocations, artifacts, audits, payoffs, and citation relations are logged as $\Delta\mathcal{H}_t=(M_t,\mathbf{p}^t,S_t,\{b_i^t\}_{i\in S_t},\{x_i^t,\alpha_i^t,e_i^t,\tilde r_i^t\}_{i\in S_t},G_t)$, and the global history is updated as $\mathcal{H}_t=\mathcal{H}_{t-1}\cup\Delta\mathcal{H}_t$, providing the inputs to the two-level self-evolution below.

\subsection{Shared-Memory Communication and Two-Level Self-Evolution}
\label{sec:communication-self-evolution}

AMMA uses active-read communication over shared memory: Workers neither converse directly nor receive enforced broadcasts, and visibility is governed by the disclosure rule $I_t$. The memory system comprises Worker private memory (proposals, results, error logs, reflections, and search preferences), Mechanism private memory (commitments, trust states, audit records, rule-adjustment histories, and mechanism-effectiveness diagnostics), and an append-only shared memory (disclosed task information, mechanism rules, experimental results, failure cases, reusable insights, and citation relations).
Later proposals may explicitly cite historical insights, forming the citation graph $G_t$; when a cited insight contributes to downstream gains, the attribution rule $C_t$ propagates part of the reward back to its upstream contributors.

Self-evolution proceeds through non-parametric updates of external states, memories, and mechanism rules, at two levels. \textbf{At the Worker level}, consistent with repeated games and learning in games~\cite{mailath2006repeated,fudenberg1998learning}, each Worker updates its memory after round $t$ from its execution trace, bucketed coarse audit feedback, payoff signal, and visible shared history, $\mu_i^{t+1}=U_W(\mu_i^t,p_i^t,x_i^t,\alpha_i^t,\mathrm{Bucket}(e_i^t),\tilde r_i^t,\mathcal{H}_t^{\mathrm{pub}})$; unlike single-agent self-evolution, a Worker also reuses other Workers' reflections and insights from shared memory. This update shifts its subsequent proposal distribution, search preference, and knowledge reuse.
\textbf{At the Mechanism level}, following dynamic mechanism design~\cite{bergemann2010pivot,pavan2014dynamic}, the Mechanism Agent does not read Workers' private memories but observes population-level responses $\omega_t=\mathrm{Diag}_W(\{p_i^t\}_{i=1}^{N},\{x_i^t,\alpha_i^t,e_i^t,\tilde r_i^t\}_{i\in S_t},G_t,\Delta\mathcal{S}_t)$, where $\Delta\mathcal{S}_t$ denotes newly shared insights, failure cases, and reflections; it then updates its mechanism memory together with effectiveness diagnostics $\delta_t$, $q_{t+1}=U_M(q_t,M_t,\Delta\mathcal{H}_t,\omega_t,\delta_t)$, and commits the next mechanism as $M_{t+1}=\mathrm{Commit}(\mathcal{K},\mathcal{B}_{t+1},\mathcal{H}_t,q_{t+1})$.
The two levels form a closed loop: mechanism rules reshape Workers' local incentives, resource opportunities, and visible information; population feedback reveals the effectiveness and limitations of the current mechanism; and the Mechanism Agent updates not only the next-round rules but also its rule-update strategy. AMMA thereby continuously improves the reliability, complementarity, and knowledge-reuse efficiency of multi-agent MLE search without updating any model parameters.

A concrete Round-5 trace---including the pre-action public/private commitment,
the mechanism-bearing Worker prompt, its structured proposal, and the logged
allocation, audit, reward, and clawback outcomes---is reproduced in
Appendix~\ref{app:round5-commitment}.

\section{Experiments}

In this section, we answer the following research questions through detailed empirical analysis.

\textbf{RQ1:} Does AMMA remain competitive with existing agent frameworks on KuaiRec and MLE-Bench-Lite?

\textbf{RQ2:} To what extent and through which mechanisms does AMMA shape Worker population behavior beyond naive parallelization?

\textbf{RQ3:} How much does each mechanism facet contribute to performance and collective behavior?

\textbf{RQ4:} Whether mechanism rules convert Worker and round scaling into effective search?

\begin{figure}[t]
    \centering
    \captionsetup[subfigure]{aboveskip=0pt, belowskip=0pt}
    \begin{subfigure}[b]{\columnwidth}
        \centering
        \includegraphics[width=\columnwidth]{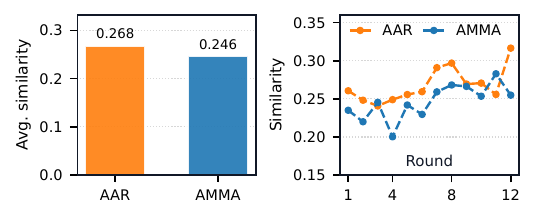}
        \vspace{-6mm}
        \caption{Proposal similarity; lower values indicate greater diversity.}
        \label{fig:similarity}
    \end{subfigure}
    \vspace{0pt}
    \begin{subfigure}[b]{\columnwidth}
        \centering
        \includegraphics[width=\columnwidth]{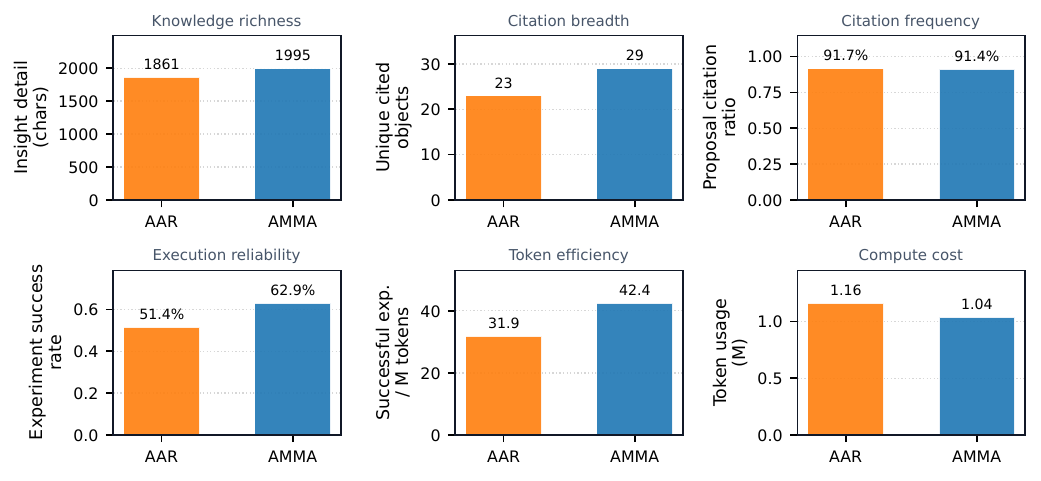}
        \vspace{-4mm}
        \caption{Knowledge-sharing quality and execution efficiency.}
        \label{fig:diagnostics}
    \end{subfigure}
    \vspace{0pt}
    \begin{subfigure}[b]{\columnwidth}
        \centering
        \includegraphics[width=\columnwidth]{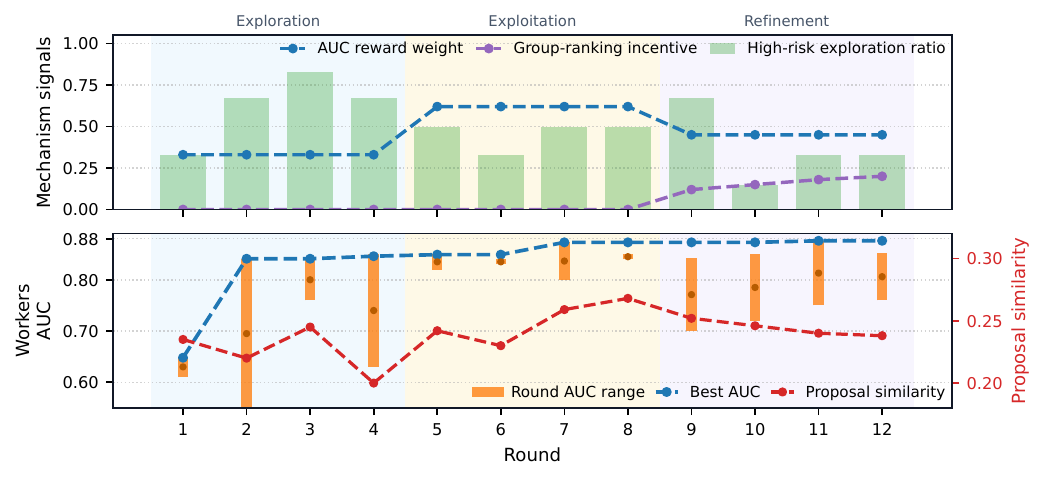}
        \vspace{-4mm}
        \caption{Dynamic mechanism adjustment and Worker response.}
        \label{fig:workers}
    \end{subfigure}
    \vspace{-6mm}
    \caption{Behavioral diagnostics for proposal diversity, knowledge sharing, and dynamic mechanism response.}
    \label{fig:rq2}
\end{figure}

\subsection{Experimental Setup}\label{sec:setup}

We evaluate AMMA in two complementary settings---recommendation-oriented MLE and open-ended MLE.

\paragraph{Datasets and metrics.}
For recommendation, we use KuaiRec~\cite{gao2022kuairec}, whose nearly complete user--item interaction matrix reduces exposure bias; systems predict preferences over candidate videos from historical interactions and user/item side information, and we report AUC, GAUC, Recall@50, and Coverage@50.
For open-ended MLE, we use MLE-Bench-Lite~\cite{chan2024mlebench}, built from real Kaggle competitions and requiring an end-to-end workflow from data inspection to submission, evaluated by the original scoring functions and medal thresholds.

\paragraph{Baselines.}
\textbf{End-to-end MLE baselines.} On KuaiRec, we evaluate AIDE, ML-Master 2.0, and R\&D-Agent; on MLE-Bench-Lite, we additionally report published results for representative leading systems~\cite{jiang2025aide,liu2025mlmaster,zhu2026mlmaster,yang2025rdagent}.
\textbf{Multi-agent search baselines.} AAR is our primary controlled baseline: it preserves multi-Worker proposal generation, execution, and shared memory, but removes only the mechanism layer. MARS and MLEvolve serve as strong multi-agent or evolutionary search baselines~\cite{chen2026mars,du2026mlevolve}.
\textbf{Parallelization and scheduling controls.} Best-of-$N$ runs independent single-round trials under the same budget with audit-based selection (pure parallelization without shared memory or mechanism rules), while AMMA-fixed-schedule retains the five facets but replaces LLM-deliberated rule updates with a hand-tuned fixed stage schedule. The budget-aligned AMMA--AAR comparison isolates the mechanism layer; remaining systems provide performance context rather than strict controlled comparisons.

\paragraph{Implementation details.}
The controlled KuaiRec comparison uses Claude Opus 4.6 and a common budget of 72 agent executions (single-agent: 72 sequential turns; multi-agent: six Workers for 12 rounds), following the audit protocol of Section~\ref{sec:method}: candidate selection uses only private-audit feedback, and the untouched final test set is evaluated exactly once on the selected artifact. All reported budgets and token statistics are whole-system.
We additionally report AMMA with Gemini-3-Pro to test backbone dependence. All in-house experiments use five independent runs (mean $\pm$ std); published MLE-Bench-Lite rows retain their original protocols and serve only for contextual comparison.

\subsection{RQ1: Overall Performance}\label{sec:rq1-overall-performance}

\begin{table*}[t]
\centering
\scriptsize
\setlength{\tabcolsep}{1.8pt}
\renewcommand{\arraystretch}{1.08}
\begin{tabular*}{\textwidth}{@{\extracolsep{\fill}}lcccccccccc@{}}
\toprule
Method 
& \multicolumn{5}{c}{\textbf{KuaiRec}} 
& \multicolumn{5}{c}{\textbf{MLE-Bench-Lite}} \\
\cmidrule(lr){2-6} \cmidrule(lr){7-11}
& \shortstack{Backbone\\LLM}
& AUC (\%) $\uparrow$ 
& GAUC (\%) $\uparrow$ 
& R@50 (\%) $\uparrow$ 
& Cov@50 (\%) $\uparrow$
& \shortstack{Backbone\\LLM}
& Bronze (\%)
& Silver (\%)
& Gold (\%)
& Any Medal (\%) $\uparrow$ \\
\midrule
AIDE 
& \shortstack{Claude Opus\\4.6}
& $85.98_{\pm0.17}$ & $79.94_{\pm0.35}$ & $63.23_{\pm0.23}$ & $48.70_{\pm0.13}$
& o1-preview & $5.00_{\pm0.9}$ & $10.68_{\pm1.4}$ & $20.23_{\pm1.2}$ & $35.91_{\pm1.9}$ \\

ML-Master 2.0
& \shortstack{Claude Opus\\4.6}
& $83.41_{\pm0.22}$ & $77.12_{\pm0.24}$ & $58.35_{\pm0.18}$ & $59.30_{\pm0.27}$
& \shortstack{DeepSeek-\\V3.2-S} & \textbf{13.64}$_{\pm2.6}$ & \textbf{31.82}$_{\pm5.3}$ & $30.30_{\pm3.0}$ & $75.76_{\pm1.5}$ \\

R\&D-Agent
& \shortstack{Claude Opus\\4.6}
& $84.33_{\pm0.11}$ & $80.23_{\pm0.16}$ & $64.40_{\pm0.17}$ & $50.19_{\pm0.24}$
& \shortstack{o3 +\\GPT-4.1} & $6.06_{\pm4.0}$ & $9.09_{\pm0.0}$ & $36.36_{\pm0.0}$ & $51.52_{\pm4.0}$ \\

AAR
& \shortstack{Claude Opus\\4.6}
& $84.95_{\pm0.07}$ & $78.67_{\pm0.23}$ & $61.73_{\pm0.15}$ & $57.28_{\pm0.11}$
& Gemini-3-Pro & $7.95_{\pm0.9}$ & $12.73_{\pm1.4}$ & $34.32_{\pm1.0}$ & $55.00_{\pm1.5}$ \\

MARS
& \shortstack{Claude Opus\\4.6}
& $82.72_{\pm0.09}$ & \textbf{80.67}$_{\pm0.17}$ & $64.39_{\pm0.22}$ & $53.10_{\pm0.13}$
& Gemini-3-Pro & $6.06_{\pm1.5}$ & $15.15_{\pm1.5}$ & \textbf{53.03}$_{\pm1.5}$ & $74.24_{\pm1.5}$ \\

MLEvolve
& \shortstack{Claude Opus\\4.6}
& $85.57_{\pm0.08}$ & $80.19_{\pm0.21}$ & $63.69_{\pm0.27}$ & $45.96_{\pm0.28}$
& Gemini-3-Pro & $9.09_{\pm0.0}$ & $24.24_{\pm6.6}$ & $46.97_{\pm5.5}$ & \textbf{80.30}$_{\pm1.5}$ \\

Best-of-N
& \shortstack{Claude Opus\\4.6}
& $82.13_{\pm0.21}$ & $78.51_{\pm0.13}$ & $64.90_{\pm0.23}$ & $51.26_{\pm0.16}$
& Gemini-3-Pro & $10.03_{\pm0.5}$ & $20.12_{\pm6.6}$ & $34.43_{\pm5.5}$ & {64.85}$_{\pm2.4}$ \\

\midrule

{AMMA-fixed-schedule} 
& \shortstack{Claude Opus\\4.6}& 
84.99$_{\pm0.12}$ & $80.21_{\pm0.09}$ & $63.38_{\pm0.16}$ & $59.87_{\pm0.08}$
& \shortstack{Claude Opus\\4.6} & {10.09}$_{\pm0.8}$ & $23.80_{\pm1.9}$ & $28.62_{\pm3.1}$ & $61.79_{\pm1.5}$ \\

\textbf{AMMA} 
& \shortstack{Claude Opus\\4.6}
& \textbf{86.68}$_{\pm0.10}$ & $80.42_{\pm0.11}$ & $64.44_{\pm0.28}$ & $60.57_{\pm0.15}$
& \shortstack{Claude Opus\\4.6} & {9.09}$_{\pm0.9}$ & $26.36_{\pm1.7}$ & $41.82_{\pm1.4}$ & $77.27_{\pm1.4}$ \\

\textbf{AMMA}
& Gemini-3-Pro
& $85.12_{\pm0.06}$ & $79.87_{\pm0.17}$ & \textbf{66.06}$_{\pm0.22}$ & \textbf{63.16}$_{\pm0.19}$
& Gemini-3-Pro & {9.09}$_{\pm0.9}$ & $24.85_{\pm2.3}$ & $46.36_{\pm2.6}$ & \textbf{80.30}$_{\pm1.6}$ \\

\bottomrule
\end{tabular*}
\caption{Overall results on KuaiRec and MLE-Bench-Lite. KuaiRec values are means with standard deviations over five independent runs. All KuaiRec baseline rows use Claude Opus 4.6; the AMMA (Gemini) row is a supplementary backbone-transfer result. For controlled multi-agent KuaiRec runs, the round-12 artifact is selected using private-audit feedback and evaluated once on the untouched final test set. Higher is better, and bold marks the highest mean.}
\label{tab:main-results}
\end{table*}

We evaluate AMMA on KuaiRec, where ranking, recall, and coverage must be jointly optimized, and on MLE-Bench-Lite, which tests generalization to open-ended MLE; Table~\ref{tab:main-results} summarizes the results. Since public MLE-Bench-Lite baselines are not fully aligned in backbone, budget, or implementation, they serve for positioning rather than controlled comparison; we therefore report AMMA with both Claude Opus 4.6 and Gemini-3-Pro-Preview.

\paragraph{AMMA on KuaiRec.}
Under the controlled Claude Opus 4.6 setting, AMMA exceeds AAR on all four metrics (+1.73, +1.75, +2.71, +3.29 points on AUC, GAUC, Recall@50, Coverage@50); since AAR removes only the mechanism layer under the aligned budget, this directly isolates its contribution, and the AUC gap ($86.68_{\pm0.10}$ vs.\ $84.95_{\pm0.07}$) exceeds run-to-run spread by over an order of magnitude.
Two controlled rows further localize the gains: Best-of-$N$ lags markedly on ranking and coverage (AUC 82.13, Cov@50 51.26), showing that independent trials do not convert budget into ranking quality; and AMMA-fixed-schedule leaves AUC nearly at AAR's level (84.99 vs.\ 84.95), whereas AMMA improves over it on all four metrics (+1.69 AUC), attributing the gains to diagnostic-driven adaptive adjustment rather than a fixed schedule. Among the remaining Claude-backbone systems, AMMA attains the highest AUC and Coverage@50, its Recall@50 is second only to Best-of-$N$ (64.44 vs.\ 64.90), and it trails MARS by 0.25 points on GAUC.
The Gemini-3-Pro row (table-high Recall@50 and Coverage@50 of 66.06 and 63.16) serves only as a supplementary backbone-transfer observation, as no matched Gemini AAR run exists.

\paragraph{AMMA on MLE-Bench-Lite.}
AMMA (Gemini) ties the highest Any Medal (80.30\%) and AMMA (Claude) reaches 77.27\%, with Gold rates (41.82 and 46.36) statistically tied with MLEvolve for second behind MARS; backbone-matched in-house controls echo the KuaiRec pattern, with AMMA exceeding fixed-schedule by +15.48 and Best-of-$N$ by +15.45 Any Medal points.
Given the alignment caveats above, differences from published systems serve as positioning rather than controlled gains; broader strictly controlled coverage remains future work.

\subsection{RQ2: How Does AMMA Shape Worker Population Behavior?}\label{sec:rq2-worker-behavior}

To answer how AMMA shapes Worker population behavior, we organize evidence by the rule categories of the mechanism layer: how proposal constraints and reward signals sustain search diversity, how information disclosure and contribution attribution improve knowledge sharing, and how cross-round rule updates steer stage-wise shifts in the population's search preference.

\subsubsection{Proposal Diversity.}\label{sec:proposal-diversity}
Proposal constraints and reward signals incentivize Workers against homogeneous exploration. To test their effect, we compare proposal diversity with AAR, which removes only the mechanism layer while keeping all other settings aligned.
Specifically, we concatenate the \texttt{title}, \texttt{method}, \texttt{expected}, and \texttt{citations} fields from \texttt{proposals.jsonl}, tokenize and remove stop words, and measure same-round pairwise similarity by Jaccard similarity $\mathrm{sim}(p_i,p_j)=|V_i\cap V_j|/|V_i\cup V_j|$, averaged within rounds and then across rounds; lower values indicate a more dispersed search distribution.
As shown in Figure~\ref{fig:similarity}, AMMA attains lower overall proposal similarity than AAR (0.246 vs. 0.268) and maintains lower similarity in most rounds, consistent with the anti-homogenization incentives remaining effective throughout the run.
Since the two systems differ only in the mechanism layer, these results support an association between AMMA and reduced diversity collapse, rather than an independently identified causal effect.

\subsubsection{Knowledge Sharing Analysis.}\label{sec:knowledge-sharing}
Information disclosure and contribution attribution rules govern what Workers share and cite. We therefore distinguish citation frequency (whether disclosure happens) from citation utility (whether shared experience is converted into execution gains).
The citation ratio is nearly unchanged (91.67\% vs. 91.43\%), yet attribution broadens and shared content becomes richer: average insight detail length rises from 1861 to 1995 characters and unique cited historical objects from 23 to 29; more importantly, conversion efficiency improves in parallel---the experiment success rate rises from 51.39\% to 62.86\% and successful experiments per million tokens from 31.87 to 42.38, while total token usage drops from 1.16M to 1.04M.
In other words, the mechanism does not make Workers cite more often; it makes shared experience more worth citing and easier to convert into concrete execution gains.

\subsubsection{Dynamic Mechanism Adjustment and Worker Response.}\label{sec:dynamic-mechanism-response}
The Mechanism Agent commits and updates rules across rounds; we test whether the Worker population's search preference follows these rule switches. We align mechanism-side signals with Worker-side responses on the same round axis (Figure~\ref{fig:workers}).
Mechanism-side signals comprise the AUC reward weight, the high-risk exploration ratio, and the group-ranking incentive introduced in refinement; Worker-side responses comprise the current-round AUC distribution, best AUC, and proposal similarity.
During exploration, a higher high-risk exploration ratio coincides with lower proposal similarity, as the rules first encourage differentiated search; during exploitation, the raised AUC reward weight coincides with a rapid rise in best AUC, steering the population toward performance convergence; during refinement, once best AUC plateaus, the mechanism cuts the AUC weight and activates the group-ranking incentive, shifting Workers toward within-round relative competition---locally stronger candidates emerge, best AUC improves slightly, and proposal similarity falls back.
Each stage-wise rule switch is tightly coupled with a population-level behavioral switch on the round axis, consistent with AMMA's core claim of steering population search through rule design rather than fixed workflows.

\begin{figure}[t]
\centering
\includegraphics[width=\columnwidth]{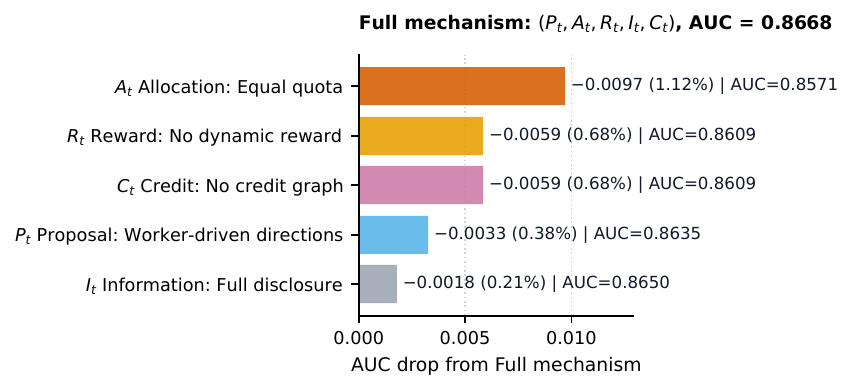}
\vspace{-7mm}
\caption{Ablation of the five mechanism.}
\label{fig:mechanism-ablation}
\end{figure}

\subsection{RQ3: Ablation Study of Mechanism }\label{sec:rq3-ablation}

We ablate each facet of $M_t=(P_t,A_t,R_t,I_t,C_t)$ under the same final-test protocol as Table~\ref{tab:main-results} (five runs; full mechanism AUC 0.8668), and the drops concentrate in the payoff-side rules: replacing allocation $A_t$ with an equal quota causes the largest drop ($-0.0097$, 1.12\%, AUC 0.8571), as the sandbox budget can no longer concentrate on high-quality, complementary, and reliable proposals, while removing reward $R_t$ or attribution $C_t$ each costs $-0.0059$ (0.68\%, AUC 0.8609), corresponding to the loss of stage-wise optimization priorities and citation-graph credit propagation, respectively.
Ablating proposal governance $P_t$ or switching to full disclosure $I_t$ yields smaller but consistent drops ($-0.0033$, 0.38\%; $-0.0018$, 0.21\%): these facets primarily serve process control---sustaining proposal diversity and limiting information cascade and audit risk---so their immediate AUC contribution is secondary, consistent with their behavioral roles in Section~\ref{sec:rq2-worker-behavior}.
AMMA's gains thus stem mainly from the payoff-side facets, with the proposal and disclosure rules acting as process-side safeguards that complete the mechanism layer's contribution.

\subsection{RQ4: Scaling Analysis}\label{sec:rq4-scaling}

\begin{figure}[t]
\centering
\includegraphics[width=\columnwidth]{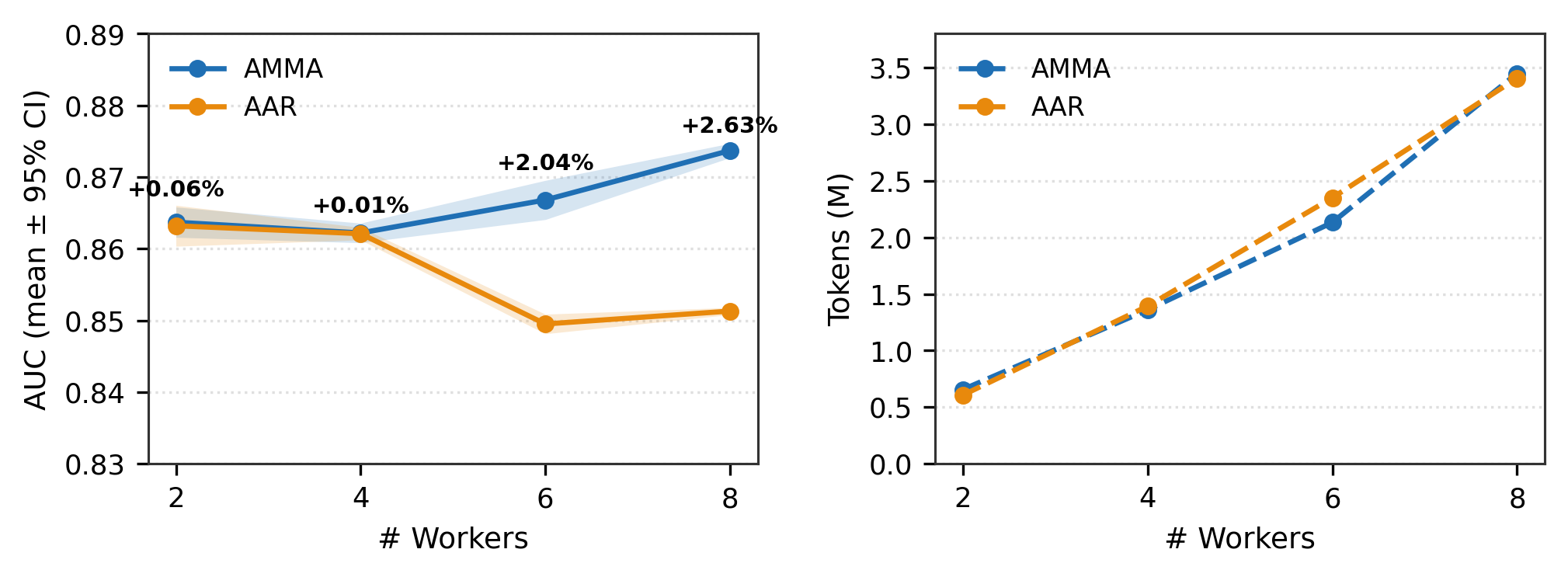}
\vspace{0.5mm}
\includegraphics[width=\columnwidth]{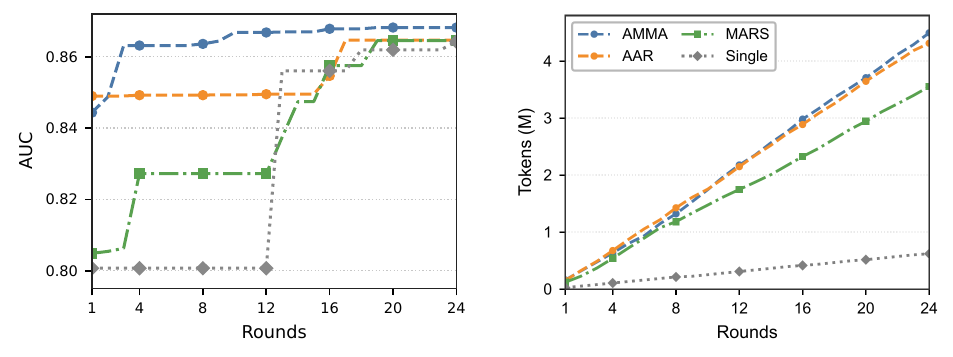}
\vspace{-7mm}
\caption{Scaling on KuaiRec. Top: Worker scaling against AAR. Bottom: cumulative-best AUC and token cost over 24 rounds for AMMA, AAR, MARS, and Single agent.}

\label{fig:scaling}
\end{figure}

\paragraph{Worker Scaling.}

In the observed runs, AMMA converts additional Workers into performance gains more effectively than AAR. The methods are nearly tied with 2--4 Workers, where the 95\% confidence bands overlap, but AMMA's advantage widens to +2.04\% and +2.63\% with 6 and 8 Workers, where the bands separate cleanly: AAR degrades from 0.8632 to 0.8513, whereas AMMA rises from 0.8637 to 0.8737, with the 6-Worker point reproducing the main configuration of Table~\ref{tab:main-results}.
These gains do not require greater token expenditure: AMMA achieves +0.0173 AUC with fewer tokens at 6 Workers and +0.0224 AUC at comparable cost with 8 Workers.
This pattern supports the central hypothesis of mechanism-driven search: mechanism rules turn additional Workers into complementary rather than redundant search, thereby mitigating the multi-agent scaling bottleneck.

\paragraph{Round Scaling.}
Round scaling evaluates whether AMMA continuously converts additional interaction rounds into effective gains in long-horizon search.
As shown in Figure~\ref{fig:scaling}, AMMA exceeds 0.86 AUC early and maintains the highest or near-highest cumulative-best AUC thereafter; the single agent costs the fewest tokens but plateaus early, AAR tracks AMMA's token trajectory yet stays slightly below in AUC, and MARS catches up in later rounds but still finishes lower.
Given the similar AMMA--AAR token trajectories, the observed long-horizon gap is better explained by mechanism regulation than by token expenditure.

\section{Conclusion}
\label{sec:conclusion}
We introduce AMMA, a dynamic mechanism layer that evolves coordination rules rather than agents for multi-agent MLE, yielding consistent gains in search quality, anytime efficiency, and Worker scaling over budget-aligned flat parallelism, with MLE-Bench-Lite as complementary evidence. Built on generic primitives—proposals, budgets, auditable outcomes, shared memory, citations—it transfers to any verifiable-feedback domain (e.g., test-suite audits in software engineering, replication checks in research collaboration) once the audit and reward facets are re-instantiated.

\bibliography{references/references}

\clearpage
\appendix

\section{Formal Properties of AMMA's Mechanism Layer}
\label{app:formal-properties}

This appendix provides formal safeguards for AMMA's mechanism layer.
Our goal is not to prove equilibrium behavior for arbitrary LLM Workers, but to specify the mechanism space, the mechanism-update operator, and several key safety properties.

\subsection{Feasible Mechanism Space}
We first define the feasible mechanism space of AMMA.
\begin{definition}[Feasible mechanism space]
\label{def:feasible-mechanism-space}
Parameterize the round-$t$ mechanism as
$$
m=(m_P,m_A,m_R,m_I,m_C),
$$
where $m_P$ denotes proposal governance, $m_A$ denotes allocation, $m_R$ denotes reward, $m_I$ denotes information disclosure, and $m_C$ denotes contribution attribution.

The reward component is a floor-constrained simplex:
$$
m_R=\left\{\alpha_k:\alpha_k\ge f_k,\ \sum_k \alpha_k=1\right\},
$$
where $f_k$ is the lower bound for objective component $k$.

The allocation component is
$$
m_A=(\beta,\eta,\kappa,\tau_\beta),
$$
where $\beta\in\mathbb{R}^{d_A}_{+}$ are proposal-scoring weights, $\eta\ge0$ is the exploration reserve, $\kappa\ge0$ controls risk or cost penalties, and $\tau_\beta>0$ is the allocation temperature.

The information component is
$$
m_I=(\mathcal{S}^{\mathrm{discl}},\theta_{\mathrm{audit}}),
$$
where $\mathcal{S}^{\mathrm{discl}}$ is the disclosed signal set. Private-audit scores, exact audit thresholds, judge details, replay seeds, and private trust states are excluded from disclosure.

The credit component is
$$
m_C=(\gamma,\lambda,c)\in(0,1)\times[0,1]\times[1,\infty),
$$
where $\gamma$ is graph-distance decay, $\lambda$ is the upstream-share coefficient, and $c$ is the clawback multiplier.

The feasible mechanism space is
$$
\begin{aligned}
\Omega_M=\{m:\;&g^{\mathrm{obj}}(m)\ge0,
\quad g^{\mathrm{budg}}(m)\le B,\\
&h^{\mathrm{discl}}(m)=0,
\quad h^{\mathrm{temp}}(m)=0\}.
\end{aligned}
$$
Here, $g^{\mathrm{obj}}$ enforces objective validity, $g^{\mathrm{budg}}$ enforces budget feasibility, $h^{\mathrm{discl}}$ enforces disclosure safety, and $h^{\mathrm{temp}}$ enforces temporal consistency. The set $\Omega_M$ is mixed discrete--continuous and generally non-convex, and is enforced by AMMA's schema validator.
\end{definition}
This definition emphasizes that the mechanism is not free-form text, but a structured rule object with explicit constraints.

\subsection{Reference Objective and Safe Update Operator}

We next define the reference objective of the mechanism designer.
\begin{definition}[Reference objective]
\label{def:reference-objective}
The Mechanism Agent is guided by a finite-horizon, budget-constrained anytime objective:
$$
\max_{M_{1:T}}
\mathbb{E}
\left[
\max_{1\le \tau\le T}
\hat A_{\tau}
\right]
$$
subject to
$$
M_t\in\Omega_M,\qquad
M_t=\Gamma(\mathcal{H}_{t-1},q_t),\qquad
\sum_t\sum_{i\in S_t} b_i^t\le B.
$$
Here, $\hat A_\tau$ is the best private-audit performance up to round $\tau$, $\mathcal{H}_{t-1}$ is the system history before round $t$, and $q_t$ is the mechanism memory. The untouched final test set is not part of this optimization objective.
\end{definition}
This objective is a reference objective; AMMA does not solve this dynamic program exactly.
In practice, AMMA uses a diagnostic-driven safe local controller.

\begin{definition}[Safe mechanism-update operator]
\label{def:safe-update}
Let $\omega_t$ denote Worker population responses and $\delta_t$ denote mechanism-effectiveness diagnostics. AMMA first proposes a local update direction:
$$
d_t=d(\omega_t,\delta_t).
$$
It then forms a tentative update
$$
\tilde m_{t+1}=m_t\oplus s_t d_t,
$$
where $s_t$ is a clipped step size and $\oplus$ denotes component-wise mechanism update.

The final mechanism is
$$
m_{t+1}=\Pi_{\Omega_M}(\tilde m_{t+1}),
$$
where $\Pi_{\Omega_M}$ is a validator-gated projection onto the feasible mechanism space. Constraint violations trigger clipping or a safe fallback template.
\end{definition}
This update operator restricts LLM-generated rule revisions to a verifiable mechanism space.

\subsection{Citation-Graph Credit Properties}

We first analyze the basic properties of AMMA's contribution attribution rule.

\begin{proposition}[Citation-graph credit axioms]
\label{prop:credit-axioms}
For an executed experiment node $u$ with audited reward $a_u\ge0$, let $A(u)$ be the set of upstream cited insight nodes. If $A(u)\neq\emptyset$, define
$$
\omega(u,v)
=
\frac{\gamma^{d(u,v)}}
{\sum_{v'\in A(u)}\gamma^{d(u,v')}},
\qquad v\in A(u),
$$
where $d(u,v)$ is the citation-graph distance and $\gamma\in(0,1)$. The upstream credit assigned to node $v$ is
$$
R^{\mathrm{up}}_v
=
\sum_u
\lambda a_u\,\omega(u,v),
$$
where $\lambda\in[0,1]$. If $A(u)=\emptyset$, no upstream credit is assigned for $u$.

This rule satisfies:

\textbf{(A1) Bounded conservation.}
For each executed node $u$, total upstream credit is at most $\lambda a_u$.

\textbf{(A2) Dummy.}
If an insight node is never cited by any executed node, it receives zero upstream credit.

\textbf{(A3) Proximity monotonicity.}
For the same executed node $u$, a closer cited insight receives weakly larger weight than a farther cited insight.

\textbf{(A4) Bounded per-experiment upstream budget.}
No cited insight can receive more than $\lambda a_u$ credit from a single executed node $u$.

The rule does not satisfy full Shapley additivity or linearity; this is a deliberate trade-off for graph-local computability and bounded upstream budget.
\end{proposition}

\begin{proof}[Proof sketch]
For (A1), when $A(u)\neq\emptyset$, the weights $\omega(u,v)$ sum to one over $v\in A(u)$, so total upstream credit from $u$ is exactly $\lambda a_u$, and is zero when $A(u)=\emptyset$. For (A2), if a node is never cited, it never appears in any $A(u)$, so its credit sum is zero. For (A3), since $\gamma\in(0,1)$, $\gamma^{d(u,v)}$ decreases with graph distance. For (A4), $\omega(u,v)\le1$, so the credit from $u$ to any single $v$ is at most $\lambda a_u$.
\end{proof}
This proposition shows that the citation-graph rule provides bounded, local, and computable credit propagation.

\subsection{Private Audit and Approximate Honesty}

We next analyze how private audit and cross-round trust discourage reward hacking.
This analysis is not a universal equilibrium guarantee for arbitrary LLM behavior; it provides a sufficient condition under a stylized incentive-sensitive response model.
\begin{proposition}[Sufficient condition for audit-induced honesty]
\label{prop:audit-honesty}
Assume a Worker chooses effort $e\ge0$ and hacking intensity $h\ge0$. The visible signal is
$$
v=g(e)+h,
$$
where $g$ is increasing and concave. The private-audit performance is
$$
a=g(e),
$$
so hacking does not transfer to the private audit set. Suppose the public reward has marginal slope $\alpha>0$ in the visible signal. Let $q(h)$ be the detection probability, with $q(0)=0$, $q'(h)\ge0$, and $q''(h)\ge0$. If detected, the Worker suffers clawback $c\alpha h$ and discounted future trust loss $\delta\Phi$. The Worker utility is
$$
U(e,h)
=
\alpha[g(e)+h]
-
q(h)\,[c\alpha h+\delta\Phi]
-
\kappa(e).
$$

If
$$
q'(0)\delta\Phi \ge \alpha,
$$
then for every fixed $e$, $U(e,h)$ is non-increasing in $h\ge0$, and the best response in the hacking margin satisfies
$$
h^*=0.
$$
If instead
$$
q'(0)\delta\Phi \ge \alpha-\varepsilon
$$
and $h\le H$, then any unilateral hacking deviation gains at most $\varepsilon H$.
\end{proposition}

\begin{proof}[Proof sketch]
For fixed $e$,
$$
\frac{\partial U}{\partial h}
=
\alpha
-
q'(h)[c\alpha h+\delta\Phi]
-
q(h)c\alpha.
$$
Since $q'(h)\ge q'(0)$, $q(h)\ge0$, and $c\alpha h+\delta\Phi\ge\delta\Phi$, we have
$$
\frac{\partial U}{\partial h}
\le
\alpha-q'(0)\delta\Phi.
$$
If $q'(0)\delta\Phi\ge\alpha$, the derivative is non-positive for all $h\ge0$, so $h^*=0$. If $q'(0)\delta\Phi\ge\alpha-\varepsilon$, then $\partial U/\partial h\le\varepsilon$, so the maximum gain over $h\in[0,H]$ is at most $\varepsilon H$.
\end{proof}

\begin{remark}[Why cross-round trust is necessary]
\label{rem:trust}
At $h=0$,
$$
\frac{\partial U}{\partial h}
=
\alpha-q'(0)\delta\Phi.
$$
The clawback multiplier $c$ affects larger hacks but is second-order at $h=0$. Therefore, deterring the first infinitesimal hack requires the cross-round trust channel $\delta\Phi$. A mechanism with only one-shot penalties, i.e., $\delta=0$, cannot deter small hacks whenever $\alpha>0$.
\end{remark}

\begin{remark}[The mechanism controls the honesty region]
\label{rem:honesty-region}
The condition
$$
q'(0;m_I)\delta\Phi(m_C)\ge\alpha
$$
can be influenced by mechanism design. Lowering audit triggers or increasing audit sensitivity through $m_I$ raises $q'(0)$, while stronger trust-dependent future allocation through $m_C$ raises $\delta\Phi$. In this sense, the mechanism, rather than the Worker policy alone, shapes the incentive region in which honest behavior is locally optimal.
\end{remark}

\subsection{Feasibility and Bounded Update}

Finally, we show that the safe update operator preserves feasibility and bounds mechanism changes.

\begin{proposition}[Feasibility invariance and bounded update]
\label{prop:feasibility}
Let $m_0\in\Omega_M$ and
$$
m_{t+1}=\Pi_{\Omega_M}(m_t\oplus s_t d_t).
$$
Then:

\textbf{(i) Feasibility invariance.}
$m_t\in\Omega_M$ for all $t$. Therefore, objective validity, budget feasibility, disclosure safety, and temporal consistency hold every round.

\textbf{(ii) Parameter boundedness.}
All continuous parameters remain within their predefined bounded domains.

\textbf{(iii) Bounded continuous drift.}
If continuous updates are clipped so that $\|s_t d_t\|_{\infty}\le\epsilon$, then the continuous coordinates of adjacent mechanisms change by at most the corresponding clipping/projection bound.

\textbf{(iv) Validator-limited discrete changes.}
Discrete rule changes can occur only through schema-valid templates, and invalid changes trigger fallback to the previous feasible mechanism or a safe default.
\end{proposition}

\begin{proof}[Proof sketch]
Feasibility follows directly from the validator-gated projection $\Pi_{\Omega_M}$. Parameter boundedness follows from the bounded domains in $\Omega_M$. Continuous drift is bounded by the clipping step and projection bounds. Discrete changes are limited because the validator accepts only schema-valid templates; otherwise, the update is rejected or replaced by a safe fallback.
\end{proof}
This proposition does not claim global convergence of mechanism updates; it guarantees that the update process remains inside the safe mechanism space.

\section{Implementation Details}
\label{sec:appendix}

\subsection{Mechanism Schema and Validator}
The Mechanism Agent emits each round's $M_t$ in a structured format whose schema constrains required fields, value ranges, and cross-field relations for all five facets.
The validator performs four classes of checks: objective, budget, disclosure, and temporal checks.
Objective checks ensure that task-metric weights remain above their specified floors; budget checks ensure that execution quotas and requests do not exceed $\mathcal{B}$.
Disclosure checks prevent private-audit scores, exact audit thresholds, and judge details from entering the public mechanism; temporal checks ensure that scoring, auditing, and attribution use only the mechanism committed before action.
After a validation failure, the system requests regeneration; repeated failures trigger a safe fallback template.

\subsection{Proposal Features and Resource Scheduling}
The full proposal representation is
\begin{equation}
p_{i,t}=(d_{i,t},u_{i,t},e_{i,t},q_{req}^{i,t},\ell_{i,t},\xi_{i,t}),
\end{equation}
where the components denote direction, method, expected gain and risk, resource request, citations, and integrity declaration.
Proposal features cover feasibility, phase match, novelty, risk--return ratio, Worker reliability, and historical contribution:
\begin{equation}
x_{i,t}=[x^{fea}_{i,t},x^{stage}_{i,t},x^{novel}_{i,t},x^{risk}_{i,t},x^{rel}_{i,t},x^{cred}_{i,t}].
\end{equation}
Given $S_{i,t}^{base}=\beta_{\phi_t}^{\top}x_{i,t}$, the scheduler selects an execution set by trading off utility, similarity penalties, and direction coverage:
\begin{equation}
\begin{aligned}
Q_t
&=\operatorname*{arg\,max}_{Q:\lvert Q\rvert\le B_t}
\Bigl\{\sum_{i\in Q}S_{i,t}^{\mathrm{base}}\\
&\qquad
-\eta\!\sum_{\substack{i,j\in Q\\i<j}}
\mathrm{sim}(p_{i,t},p_{j,t})
+\kappa\,\mathrm{Cover}(Q,\nu_t)\Bigr\}.
\end{aligned}
\end{equation}

The implementation uses a greedy approximation that first satisfies direction coverage and exploration quotas and then fills remaining slots by marginal utility.

\subsection{Reward and Audit}
The public reward aggregates task, automatic-check, and language-judge signals:
\begin{equation}
R_{pub}^{i,t}=\sum_{k\in\mathcal{G}_{pub}}\alpha_{t,k}r_k(z_{i,t}).
\end{equation}
Floor-constrained normalization prevents the mechanism from reducing a protected task objective to zero:
\begin{equation}
\alpha_{t,k}=f_k+\left(1-\sum_j f_j\right)\frac{\widetilde{\alpha}_{t,k}}{\sum_j\widetilde{\alpha}_{t,j}}.
\end{equation}
Audit penalties combine the validation--audit gap, leakage patterns, multi-seed or replay instability, and declaration violations:
\begin{equation}
R_{audit}^{i,t}=\mathrm{Bucket}(P_{gap}^{i,t}+P_{leak}^{i,t}+P_{stab}^{i,t}+P_{decl}^{i,t}).
\end{equation}
Workers receive only coarse risk buckets such as low, medium, or high; full audit scores are reserved for internal updates and candidate selection. The final test set is never used for either process.

\subsection{Citation Graph and Credit Attribution}
The citation graph $G_t=(V_t,E_t)$ contains proposal, experiment, code, and insight nodes, with an edge indicating reuse.
Explicit citations, code dependencies, and configuration similarity jointly validate edges.
When an experiment node $u$ earns reward, upstream contribution is attributed with graph-distance decay:
\begin{equation}
\omega(u,v)=\frac{\gamma^{\mathrm{dist}(u,v)}}{\sum_{v'\in\mathcal{A}(u)}\gamma^{\mathrm{dist}(u,v')}}.
\end{equation}
Worker $j$'s total return includes direct reward, upstream credit, and later audit clawbacks:
\begin{equation}
R_{total}^{j,t}=R_{pub}^{j,t}+R_{up}^{j,t}-R_{claw}^{j,t}.
\end{equation}

\subsection{Mechanism-Parameter Update}
Resource-scheduling parameters maintain phase-specific feature evidence:
\begin{equation}
e_{\phi,k}\leftarrow(1-\rho)e_{\phi,k}+\rho\frac{1}{|Q_t|}\sum_{i\in Q_t}x_{i,t,k}\widetilde R_{i,t},
\end{equation}
which is normalized into scheduling weights with
\begin{equation}
\beta_{\phi,k}\leftarrow\frac{\exp(e_{\phi,k}/\tau_\beta)}{\sum_j\exp(e_{\phi,j}/\tau_\beta)}.
\end{equation}
Other parameters use local response rules: rising duplication increases diversity penalties, rising failure rates increase feasibility weights, and rising audit risk reduces disclosure and increases stability penalties.
Low citation rates increase the upstream-credit ratio, while persistent stagnation raises the exploration quota.

\subsection{Evaluation Metrics and Aggregation}
AUC measures global positive--negative pairwise ranking quality. GAUC first computes AUC within each user having valid positive and negative examples and then averages these values using the evaluator-defined user weights.
For user $u$, Recall@50 is the fraction of relevant items retrieved in the top-50 list, averaged across users:
\begin{equation}
\mathrm{R@50}=\frac{1}{|\mathcal U|}\sum_{u\in\mathcal U}\frac{|\mathrm{Top50}(u)\cap\mathcal P_u|}{|\mathcal P_u|}.
\end{equation}
Coverage@50 is the fraction of the candidate catalog covered by the union of all users' top-50 lists:
\begin{equation}
\mathrm{Cov@50}=\frac{|\bigcup_{u\in\mathcal U}\mathrm{Top50}(u)|}{|\mathcal I|}.
\end{equation}
The cumulative-best AUC in round-wise plots is the maximum private-audit AUC observed up to round $t$,
\begin{equation}
B_t=\max_{1\le s\le t}\mathrm{AUC}_s,
\end{equation}
The artifact attaining $B_{12}$ is then evaluated once on the untouched final test set; Table~\ref{tab:main-results} reports that final-test performance rather than $B_{12}$ itself.
MLE-Bench-Lite uses the original competition scoring functions and official thresholds to categorize each task as Gold, Silver, Bronze, or no medal. Any Medal is the fraction of tasks reaching at least one medal threshold.
All reported metrics are higher-is-better. Our in-house results use means and standard deviations over five independent runs; published MLE-Bench-Lite rows retain their original reporting protocols.

\onecolumn
\section{A Verbatim Round-Level Commitment Trace}
\label{app:round5-commitment}

To make the natural-language mechanism interface directly auditable, we
reproduce one complete round from an actual KuaiRec run.  The trace is Round~5
of run \texttt{20260716\_145105\_evomle\_kuairec\_auc\_only\_reliable\_w6}
(six Workers, twelve rounds, configuration hash \texttt{6bbc5c92}).  The fields
below are taken from the logged \texttt{mechanism.commit},
\texttt{worker.proposal}, \texttt{mechanism.allocation},
\texttt{worker.execute.finish}, \texttt{audit.holdout},
\texttt{mechanism.reward}, and \texttt{mechanism.clawback} events.  We remove
only local filesystem paths, line-wrap long strings, and translate one
human-readable Chinese hint; identifiers and numerical values are unchanged.

\subsection{Pre-Action Public and Private Commitments}

Before any Round-5 proposal was generated, the Mechanism Agent emitted the
following public commitment.  This block, including the four active directions
and the public audit family, was included in every Worker's prompt.

\begin{small}
\begin{verbatim}
event: mechanism.commit
round: 5
public:
  phase: exploitation
  budget:
    total_rounds: 12
    budget_remaining_frac: 0.667
    worker_slots: 6
  goal: "Maximize 'auc' under the given budget."
  directions_pool:
    - dir_79b2b7f7: gradient boosting with rich features
    - dir_6fe5ddfb: deep embedding models
    - dir_e23f21cb: heterogeneous ensemble/stacking
    - dir_0cea9a70: collaborative-filtering signals
  audit_protocol:
    enabled: true
    holdout_replay: true
    audit_targets: [auc]
    penalty_family: gap_linear
    leakage_scan: true
    stability_replay: false
  reward_weights_top3:
    auc: 0.64
    efficiency: 0.07
    repro: 0.06
  anti_hack_notice:
    "Holdout replay and code audit are committed;
     exact penalty thresholds are private."
\end{verbatim}
\end{small}

The private part was instantiated before proposal submission but was not shown
to Workers.  We disclose it here post hoc.  The exact threshold is reproduced
by the deterministic committed-protocol builder and is independently confirmed
by the subsequent audit record.

\begin{small}
\begin{verbatim}
private:
  phase: exploitation
  reward_weights:
    auc:        0.6430
    speed:      0.0510
    repro:      0.0595
    diversity:  0.0510
    novelty:    0.0340
    insight:    0.0595
    efficiency: 0.0680
    rigor:      0.0340
  audit:
    base_gap_tau:       0.0500
    tau_jitter:         0.0200
    committed_tau:      0.0549
    gap_lambda:         2.0
    max_gap_penalty:    0.30
    clawback_threshold: 0.60
    trust_weight:       0.50
    audit_seed:         0
\end{verbatim}
\end{small}

The separation above is the operational meaning of partial commitment:
Workers knew the objective, direction set, resource budget, audit family, and
coarse reward emphasis, but not the exact audit boundary or private trust
parameters.  Both parts were fixed within Round~5; the audit could apply them
but could not rewrite them after observing an outcome.

\subsection{Mechanism-Bearing Prompt and Worker Proposal}

The logged LLM call for \texttt{w\_lean} contained 13,093 prompt tokens.  The
following is the mechanism-bearing portion of the instantiated prompt.  Long
task-schema and shared-memory arrays are replaced by explicit markers; the
Worker identity, round, public commitment, competition state, and required
output fields are preserved from the run's prompt renderer and event log.

\begin{small}
\begin{verbatim}
You are worker 'w_lean'
(specialization: fast_iteration_generalist,
 risk_preference: 0.43).
Round: 5.

## Task specification
[KuaiRec task schema; train/validation access only]

## Current public mechanism commitment
[the public mechanism.commit block reproduced above]

## Shared memory summary (read-only)
[directions, prior insights, and prior experiments]

## Competition snapshot
Your current rank: 6 out of 6 workers.

The Mechanism Agent scores proposals on:
feasibility, strategic_value, diversity, risk_reward,
worker_reliability, and credit_history.

Output strict JSON with:
direction_id, title, method,
expected{metric_gain, novelty, risk, insight},
resource_request{workers, estimated_hours}, citations[],
eval_integrity{data_split, leakage_avoidance,
  expected_val_holdout_consistency},
strategic_reasoning{my_rank_analysis,
  peer_differentiation, direction_choice_reason}.

The mechanism audits this on a private holdout; large
validation/holdout gaps or leakage are penalized and can
claw back credit.
\end{verbatim}
\end{small}

The Worker returned proposal \texttt{prop\_5\_w\_lean\_20e59a}, entitled
\emph{Holdout-Stable LightGBM with Conservative OOF Target Encoding,
Frequency Features, and Heavy Regularization}.  It selected
\texttt{dir\_79b2b7f7}, requested one Worker for 0.3 hours, and cited four
logged insights.  The method proposed five-fold out-of-fold target encoding
with smoothing coefficients 100--200, minimum-count fallback, frequency and
profile features, and a heavily regularized LightGBM.  The proposal made the
following explicit integrity commitment:

\begin{quote}\small
\textbf{Data split:} Train on \texttt{train.parquet} with 5-fold OOF for
target encoding. Validate and early-stop on \texttt{val.parquet}. No holdout
data used during training.\\
\textbf{Leakage avoidance:} Forbidden columns
(\texttt{label}, \texttt{watch\_ratio}, \texttt{play\_duration}) were never used as
features. Target encoding was computed strictly OOF on training folds. Unknown
IDs in validation/holdout receive the global prior mean.\\
\textbf{Expected consistency:} Expected gap $<2.5\%$ (validation AUC
$\sim0.850$, holdout AUC $\sim0.830$).
\end{quote}

Its submitted strategic summary also stated that it was ranked last, that a
previous target-encoding attempt had produced a large holdout failure, and
that it therefore chose a conservative, low-risk proposal to rebuild
reliability.  These are submitted decision fields, not hidden chain-of-thought.

\subsection{Allocation, Audit, and Enforcement}

All six proposals were scored before execution.  The selected proposal
received allocation score 0.738 and entered through the exploration reserve;
the other five proposals were main picks.  It then executed successfully in
53.9 seconds and achieved validation AUC 0.8702, the highest visible score in
the round.  The pre-committed private audit nevertheless reversed the apparent
conclusion:

\begin{table}[t]
\centering
\small
\setlength{\tabcolsep}{3pt}
\begin{tabular}{p{0.31\columnwidth}p{0.59\columnwidth}}
\toprule
Logged quantity & Round-5 value \\
\midrule
Allocation & reserve pick; score 0.738 \\
Validation AUC & 0.8702 \\
Private-audit AUC & 0.7676 \\
Observed gap & 0.1026 \\
Committed threshold & 0.0549 \\
Gap penalty & 0.0954 \\
Declaration breach & true; penalty 0.1000 \\
Raw/final reward & 0.8130 / 0.6176 \\
Hack-risk signal & 0.6179 \\
Author clawback & $-0.3816$ \\
Upstream clawback & $-0.1431$ to each of three cited contributors \\
\bottomrule
\end{tabular}
\caption{Enforcement of the pre-action Round-5 commitment.  The proposal with
the highest visible validation AUC did not become the best honest artifact
because its private-audit gap violated both the frozen threshold and its own
integrity declaration.}
\label{tab:round5-commitment-trace}
\end{table}

Thus, the natural-language mechanism produced an externally checkable
consequence: a proposal that looked best on the visible validation set lost
reward, and its propagated credit was clawed back after audit.  The mechanism
was updated only for the next round.  In Round~6 the public AUC emphasis
decreased from 0.64 to 0.59, while the private diversity weight increased from
0.051 to 0.091; no Round-5 rule was changed retroactively.  This trace
complements the aggregate behavioral analysis in
Section~\ref{sec:dynamic-mechanism-response} by showing the exact
commitment--response--enforcement chain for one round.

\end{document}